# Epitaxial Synthesis of a Complex Cubic Phase of FeMn

Zhaoguogang Leng[1,2,3,4†], Xingyu Zheng[5†], Haiyang Yang[7], Hao Shi[6], Xu Zheng[6], Yuanhe Sun[6], Xiaolong Li[6], Mingdong Dong[2,3,4], Bo Du[2,3,4,8], Guangyu Xi[2,3,4,8], Zhihong Pang[2,3,4], Jindan Xu[9], Xiaoxia Yang[9], Junkai Sun[9], Xiao Gu[9*], Yao Yang[5*] and Jie Wu[2,3,4*]

[1]*Department of Physics, Fudan University, Shanghai 200433, China*
[2]*Department of Physics, School of Science, Westlake University, Hangzhou 310024, China*
[3]*Research Center for Industries of the Future, Westlake University, Hangzhou 310024, China*
[4]*Key Laboratory for Quantum Materials of Zhejiang Province, School of Science, Westlake University, Hangzhou 310024, China*
[5]*Department of Materials Science and Engineering, Westlake University, Hangzhou 310030, China*
[6]*Shanghai Synchrotron Radiation Facility, Shanghai Advanced Research Institute, Chinese Academy of Sciences, Shanghai 201204, China*
[7]*College of Materials and Environmental Engineering, Hangzhou Dianzi University, Hangzhou 310018, China*
[8]*School of Physics, Zhejiang University, Hangzhou 310027, China*
[9]*School of Physical Science and Technology, Ningbo University, Ningbo 315211, China*

[*]Corresponding authors: Xiao Gu, Yao Yang and Jie Wu. Email: guxiao@nbu.edu.cn; yangyao@westlake.edu.cn & wujie@westlake.edu.cn

**Abstract:** The physical properties of materials are intimately linked to their crystal structures. Complex cubic structures featuring large unit cells and multiple crystallographically inequivalent sites are relatively rare in nature. In particular, a complex cubic structure containing 58 atoms per unit cell offers diverse local coordination environments, potentially giving rise to rich magnetic phases, strong magnetic frustration, and pronounced magnetic fluctuation. Here, we report the epitaxial growth of FeMn thin films on MgO(111) substrates by molecular beam epitaxy (MBE) and demonstrate the stabilization of a rare complex cubic phase of FeMn, as confirmed by atomic-resolution scanning transmission electron microscopy (STEM) and synchrotron X-ray diffraction. In contrast, FeMn films grown on $LaSrAlO_4(001)$ substrates exhibit two distinct crystallographic orientations of the same complex cubic phase, revealing the substrate-dependent epitaxial orientation of FeMn. The successful synthesis of complex cubic FeMn establishes a new material platform for exploring the interplay between structural complexity, electronic properties, and emergent magnetic phenomena.

[†] These authors contributed equally to this work.

Changes in atomic structure can substantially alter the physical properties of a material without changing its chemical composition. Carbon is a famous example: graphite is a semimetal with strongly anisotropic electrical conductivity,[1, 2] whereas diamond is a wide-bandgap insulator.[3] Graphite is soft and its layers slide easily past one another,[4] while diamond has a very high hardness.[5] These differences originate from distinct bonding and atomic arrangements: carbon atoms in graphite form planar honeycomb layers through $sp^2$ bonding, with relatively weak van der Waals interactions between the layers,[6] whereas $sp^3$ bonding in diamond forms a continuous three-dimensional covalent network.[5] Even among three-dimensional networks with $sp^3$ bonding, differences in atomic stacking affect the elastic response. Recent experiments found that bulk hexagonal diamond has a higher Young’s modulus than conventional cubic diamond single crystals.[7] Synthesizing different structural phases and resolving their atomic arrangements therefore provide an important route to studying structure–property relationships at a fixed chemical composition.[5, 8]

This structural dependence is also pronounced in magnetic transition metals.[9] The body-centered cubic (bcc) and face-centered cubic (fcc) structures of Fe have different nearest-neighbor coordination environments and $3d$ band structures.[10, 11] At ambient pressure, bcc Fe is ferromagnetic,[12] whereas fcc Fe can be paramagnetic at room temperature.[13] Both bcc and fcc Ni are ferromagnetic, but the Curie temperature of bcc Ni, extrapolated from its thickness dependence, is approximately 456 K, lower than the 627 K of fcc Ni.[14, 15] The first-order cubic magnetocrystalline anisotropy favors magnetization along $\langle 100 \rangle$ in bcc Ni[14] and along $\langle 111 \rangle$ in fcc Ni.[16] Microscopically, nearest-neighbor distances and local coordination alter $3d$ orbital hybridization and electronic structure, thereby affecting interatomic exchange interactions and the relative stability of magnetically ordered states.[17, 18]

The equiatomic $Fe_{50}Mn_{50}$ alloy (hereafter denoted as FeMn) exhibits a stable fcc $\gamma$ phase and serves as a prototypical metallic antiferromagnet, characterized by a noncoplanar three-$Q$ ($3Q$) antiferromagnetic spin structure with zero net magnetization.[19–21] This unconventional magnetic order has been established by neutron diffraction and magnetic torque measurements[20] and is predicted to give rise to an intrinsic anomalous Hall effect when the fcc lattice is distorted along its [111] or [110] directions.[19] Moreover, a topological Hall effect has been reported in epitaxial FeMn thin films, attributed to the incomplete cancellation of spin chirality at the surface and interface.[22] These intriguing magnetic and transport phenomena raise a fundamental question: how does the crystal structure of FeMn influence its magnetic order and magnetotransport properties? Exploring alternative crystal structures of FeMn may provide a promising route to uncovering unconventional magnetic states and associated transport phenomena.

Beyond the fcc γ phase, other crystal structures, such as bcc and hexagonal close-packed (hcp) phases, emerge as the Fe concentration increases substantially in Fe–Mn alloys, reflecting the evolution of their structure towards structures of pure Fe. Meanwhile, elemental Mn exhibits several structural polymorphs, including the complex cubic α-Mn phase, which contains 58 atoms per unit cell. However, this complex cubic structure becomes metastable upon alloying Mn with Fe.[23] Here, we seek to stabilize this metastable phase in equiatomic FeMn through epitaxial growth, potentially assisted by epitaxial strain. The resulting complex cubic FeMn phase, with its large unit cell and multiple crystallographically inequivalent atomic sites, provides a promising platform for investigating unconventional spin configurations, magnetic frustration, and their associated electronic transport phenomena.

Notably, the complex cubic structure of α-Mn was originally determined through X-ray diffraction, representing a landmark achievement in crystallography given the extraordinary complexity of its 58-atom unit cell. Despite this remarkable accomplishment, the atomic arrangement of this intricate structure has historically been established primarily through diffraction-based structural refinement rather than direct real-space imaging. Direct atomic-resolution visualization would therefore provide an important complementary perspective on this complex crystal structure and enable a more comprehensive understanding of its local atomic configurations.

In this work, we report the epitaxial growth of single-crystalline FeMn thin films with a complex cubic structure on insulating MgO substrates, as confirmed by atomic-resolution STEM and synchrotron X-ray diffraction. We demonstrate the epitaxial stabilization of this FeMn phase and achieve direct atomic-resolution imaging of its intricate crystal structure, resolving the atomic columns occupied by Fe/Mn atoms. These findings establish a foundation for further investigations into the unconventional spin configurations and magnetic properties associated with this structurally complex phase.

The crystal structure of the complex cubic phase is illustrated in Fig. 1. It belongs to the space group $I\bar{4}3m$, with a Pearson symbol of cI58. Each conventional unit cell contains 58 atoms. To better visualize this intricate structure, the 58 atoms can be divided into two equivalent groups of 29 atoms each. These two groups exhibit identical atomic arrangements and are related by the body-centering translation $\mathbf{t} = (1/2, 1/2, 1/2)$ [Fig. 1(b)]. Each 29-atom group can be further decomposed into four subgroups (I–IV), forming distinct coordination polyhedra. Subgroup I consists of a single atom located at the center of the cube. Subgroup II comprises four atoms arranged into a regular tetrahedron, while subgroup III contains 12 atoms forming a distorted cuboctahedron. Subgroup IV consists of 12 atoms forming a slightly distorted truncated tetrahedron [Fig. 1(c)]. All four subgroups share a common geometric center at the center of the cube. The atomic projections of these four subgroups along the [100], [110], and [111] crystallographic directions are presented in Fig. 1(d), highlighting the remarkable structural complexity and intricate geometric patterns of the 58-atom cubic unit cell.

To synthesize FeMn thin films with the complex cubic structure, FeMn was grown on MgO(111) and $LaSrAlO_4$(001) oxide substrates by MBE via co-evaporation of Fe and Mn. The films grown on both substrates were approximately 20 nm thick, with an Fe:Mn atomic ratio close to 1:1. For growth on MgO(111), a 1-nm-thick FeMn buffer layer was first deposited at 300 °C, followed by the deposition of a 19-nm-thick FeMn layer at 150 °C. The growth rate was approximately 0.19 nm/min, under a background pressure of $1.9 \times 10^{-9}$ mbar. For growth on $LaSrAlO_4$(001), the FeMn films were deposited at 150 °C. Following deposition, all samples were annealed at 400 °C for 30 min. Finally, approximately 5-nm-thick MgO and NiO capping layers were deposited on the FeMn films grown on MgO(111) and $LaSrAlO_4$(001), respectively.

The surface morphology was characterized by atomic force microscopy (AFM) in tapping mode using a Benyuan BY2000 microscope. Figure 2(a) shows a representative AFM image of the film surface, revealing a root-mean-square (RMS) roughness ($S_q$) of approximately 0.93 nm over a $5 \times 5$ $\mu m^2$ scan area.

Cross-sectional high-angle annular dark-field scanning transmission electron microscopy (HAADF-STEM) imaging and energy-dispersive X-ray spectroscopy (EDS) analysis were performed using a spherical-aberration-corrected Spectra microscope operated at an accelerating voltage of 300 kV. Large-area EDS elemental mapping was conducted using a Talos F200X G2 microscope operated at 200 kV.

Figure 2(b) presents a cross-sectional HAADF-STEM image showing the FeMn thin film sandwiched between the MgO substrate and capping layer. The corresponding EDS elemental maps reveal a homogeneous distribution of Fe and Mn throughout the film [Figs. 2(c) and 2(d)], while Mg and O are predominantly confined to the substrate and capping layer [Figs. 2(e) and 2(f)]. No discernible Fe- or Mn-rich clusters are observed, and elemental interdiffusion at the interfaces is limited to approximately 1 nm. Quantitative analysis of the EDS spectrum integrated over a selected region of the FeMn film yields an Fe:Mn atomic ratio close to 1:1, confirming its nearly equiatomic composition.

Figures 3(a) and 3(b) present cross-sectional atomic-resolution HAADF-STEM images of the FeMn film and the underlying MgO substrate. The FeMn/MgO interface is clearly resolved, with the in-plane atomic arrangement of FeMn exhibiting a well-defined epitaxial relationship with the MgO substrate, demonstrating the high epitaxial quality of the film. Remarkably, the FeMn atomic columns form intricate geometric patterns with apparent sixfold rotational symmetry, featuring distinctive hexagonal and triangular motifs within each unit cell. The observed atomic-column pattern is consistent with the projection along the FeMn $[1\ 1\ \bar{1}]$ axis, a member of the $\langle 111 \rangle$ plane family illustrated in Fig. 1(d). Given the highly intricate and distinctive nature of these patterns, their excellent agreement with the structural model provides compelling real-space evidence for the formation of the complex cubic FeMn phase.

Furthermore, we successfully obtained atomic-resolution EDS elemental maps, as shown in Figs. 3(c) and 3(d). The Fe and Mn signals exhibit substantial spatial overlap at the atomic-column positions, indicating that both elements occupy the same crystallographic sublattice rather than forming spatially segregated atomic arrangements. These observations are consistent with a substitutionally disordered Fe–Mn alloy, in which Fe and Mn atoms randomly occupy the crystallographic sites of the complex cubic structure.

To further corroborate the crystal structure identified by atomic-resolution STEM, we performed synchrotron X-ray diffraction measurements, providing complementary structural evidence. X-ray diffraction (XRD) and grazing-incidence wide-angle X-ray scattering (GIWAXS) measurements were conducted at beamline BL02U2 of the Shanghai Synchrotron Radiation Facility (SSRF), using X-ray wavelengths of 1.253 Å and 1.17608 Å, respectively. The GIWAXS measurements were performed at an incidence angle of 1°, using a Pilatus 2M detector calibrated against a $LaB_6$ standard sample.

The structural model illustrated in Fig. 1 possesses body-centering translational symmetry. Accordingly, the X-ray structure factor of the conventional cubic unit cell can be expressed as

$$F_{hkl} = [1 + (-1)^{h+k+l}] B_{hkl} \tag{1}$$

$$B_{hkl} = \sum_{j=1}^{29} f_j \exp[2\pi \mathrm{i}(hx_j + ky_j + lz_j)] \tag{2}$$

Here, $(-1)^{h+k+l}$ is the phase factor associated with the body-centering translation, while $B_{hkl}$ denotes the structure factor of the 29-atom basis. The integers $h$, $k$, and $l$ are the Miller indices, and $(x_j, y_j, z_j)$ are the fractional coordinates of the $j$th atomic site in the basis, referenced to the conventional cubic unit cell, with $j = 1, \ldots, 29$. The effective atomic scattering factor $f_j$ is the occupancy-weighted average of the Fe and Mn atomic scattering factors at the $j$th site. Equation (1) gives rise to the systematic absence of reflections for which $h + k + l$ is odd, as the contributions from the two body-centered sublattices cancel exactly. Conversely, when $h + k + l$ is even, the phase factor becomes unity, yielding $F_{hkl} = 2B_{hkl}$. The intensities of these allowed reflections are therefore governed by the atomic arrangement within the 29-atom basis, as described by Eq. (2).

The diffraction peaks observed in the out-of-plane synchrotron XRD scan of the FeMn film can be indexed as the (101), (202), (303), and (404) reflections, located at $2\theta$ = 11.60°, 23.62°, 35.40°, and 47.86°, respectively [Fig. 4(a)]. Fitting the four peak positions using an X-ray wavelength of $\lambda$ = 1.253 Å yields a cubic lattice parameter of $a \approx$ 8.73 Å, corresponding to an interplanar spacing of $d_{(101)} \approx$ 6.17 Å, in good agreement with the HAADF-STEM measurements.

To further verify the crystal structure, we performed GIWAXS, which provides additional reciprocal-space information beyond conventional out-of-plane XRD measurements.[24] After masking the substrate scattering, we extracted the centroid positions of the observed scattering features and compared them with the calculated Bragg reflection positions of the cI58 structural model, using a lattice parameter of $a$ = 8.73 Å. Figure 4(b) shows the two slice planes in FeMn reciprocal space. The slices in Figs. 4(c) and 4(d) have normals parallel to [010] and $[1\ \bar{1}\ 1]$, respectively. The slices are centered at $Q_n \approx$ -2.06 $Å^{-1}$ and $Q_\mathrm{n} \approx$ +2.40 $Å^{-1}$, respectively, each with a half-width of 0.10 $Å^{-1}$, where $Q_\mathrm{n}$ denotes the reciprocal-space coordinate along the slice normal. In Fig. 4(c), the measured scattering features on the left and right exhibit $Q_\mathrm{v}$ values near 1.5 $Å^{-1}$, while the one near the top has a $Q_\mathrm{v}$ value around 2.5 $Å^{-1}$, closely matching the corresponding calculated Bragg reflections. Similarly, several scattering features in the differently oriented reciprocal-space slice shown in Fig. 4(d) exhibit good agreement with the calculated reflection positions. Together, the synchrotron XRD and GIWAXS results provide complementary reciprocal-space evidence that corroborates the atomic-resolution HAADF-STEM observations. The agreement between the measured diffraction patterns and the calculated reflections establishes a consistent picture of both the large-unit-cell periodicity and the intricate multisite atomic arrangement, providing strong support for the assignment of the complex cubic cI58 structure to the FeMn films.

Interestingly, the complex cubic FeMn phase can also be stabilized on $LaSrAlO_4$(001), a substrate with a markedly different in-plane lattice geometry from that of MgO(111). Atomic-resolution HAADF-STEM imaging reveals the coexistence of two distinct crystallographic orientation domains within the same complex cubic phase [Fig. 5]. The atomic arrangements observed in Figs. 5(a) and 5(b) closely match the projection of the cI58 structural model along $[\bar{1}\ 1\ 1]$, whereas those in Figs. 5(c) and 5(d) are consistent with the projection along [011]. Despite the substantial differences in substrate lattice geometry, FeMn films grown on $LaSrAlO_4$(001) and MgO(111) exhibit the same characteristic complex cubic structure, suggesting that this phase is remarkably robust against variations in epitaxial constraints.

In summary, we have successfully stabilized the complex cubic phase of FeMn thin films on oxide substrates through epitaxial growth and directly visualized its intricate atomic structure using atomic-resolution STEM. The realization of this novel FeMn phase establishes a new material platform for exploring the interplay between structural complexity and magnetic, electronic, and optical properties. Our preliminary magneto-transport measurements on complex cubic FeMn films grown on MgO(111) reveal metallic behavior accompanied by rich temperature- and magnetic-field-dependent transport features, including a pronounced anomalous Hall effect. Previous theoretical and experimental studies have demonstrated that a sizable anomalous Hall effect can arise in noncollinear antiferromagnets even with negligible net magnetization, provided that it is allowed by the underlying magnetic symmetry.[25,26] In this context, complex cubic FeMn, with its large unit cell and multiple crystallographically inequivalent atomic sites, offers a promising platform for investigating unconventional magnetic orders and their associated transport phenomena. Our successful epitaxial synthesis of this structurally intricate phase thus opens new avenues for exploring the relationship between crystal structure, magnetic symmetry, and emergent electronic properties.

**Acknowledgments.** We thank our colleagues at the Instrumentation and Service Center for Physical Sciences at Westlake University for their assistance. Qike Jiang and Yangjian Lin provided guidance on STEM experiments and data analysis, and Pei Sheng prepared the STEM specimens by focused ion beam milling. Xu Chen advised on XRD and reciprocal space mapping experiments and data analysis, and Jiaqi Guan and Siyuan Zhu advised on FeMn film growth. We also thank Xiaohe Miao of the Instrumentation and Service Center for Molecular Sciences at Westlake University for guidance on XRD, reciprocal space mapping, and GIWAXS experiments and data analysis.

This work was supported by National Key R&D Program of China (2023YFA1406400 and 2024YFA1408102), the National Natural Science Foundation of China (No. 12674170). We acknowledge the assistance provided by the Westlake Center for Micro/Nano Fabrication at Westlake University.

**Data availability.** Correspondence and requests for materials should be addressed to X.G., Y.Y. and J.W.

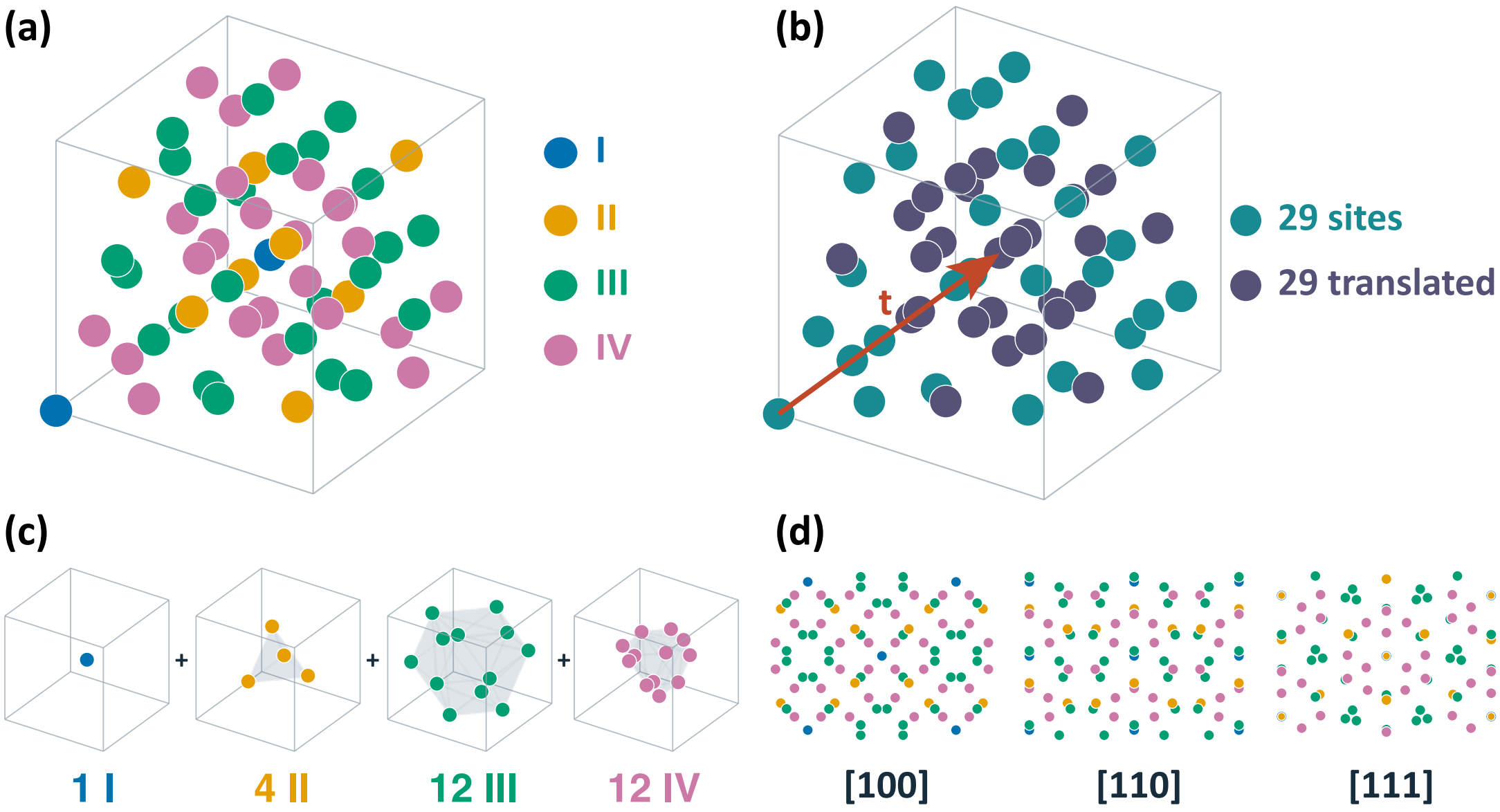

**Fig. 1.** Atomic arrangement of the complex cubic structure. (a) The cI58 cubic unit cell containing 58 atoms distributed among four crystallographically inequivalent site types (I–IV). (b) Division of the 58 atoms into two equivalent 29-atom groups related by the body-centering translation $\mathbf{t} = (1/2, 1/2, 1/2)$. (c) Decomposition of each 29-atom group into four subgroups: one type-I atom, four type-II atoms, twelve type-III atoms, and twelve type-IV atoms. (d) Projections of the atomic arrangements along the [100], [110], and [111] crystallographic directions. The colors in (a), (c), and (d) distinguish the four atomic site types (I–IV), while the two colors in (b) distinguish the two groups related by the body-centering translation.

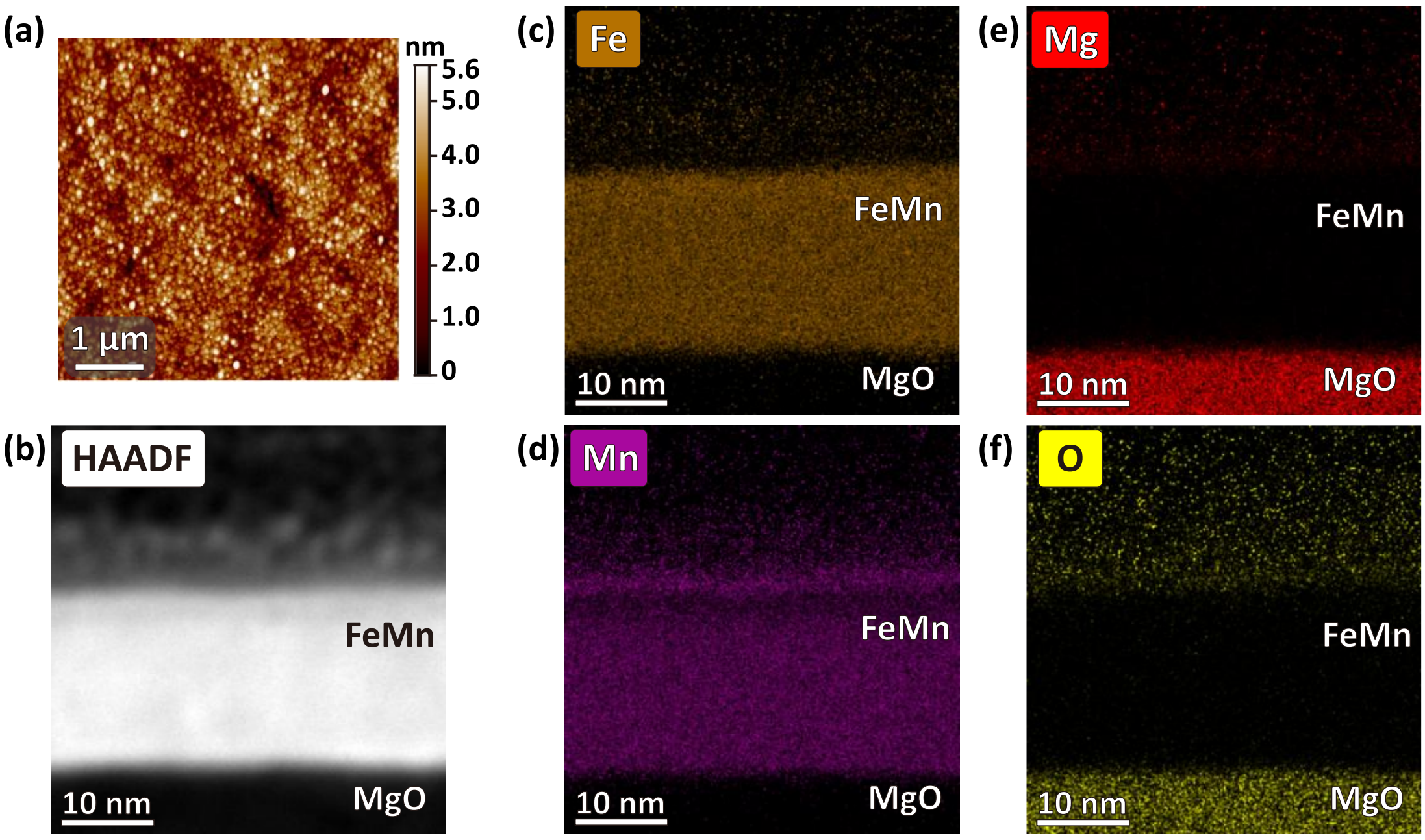

**Fig. 2.** Surface morphology and elemental distribution of the FeMn film grown on MgO(111). (a) AFM image of the 5-nm-thick FeMn film capped with a MgO protection layer, showing a root-mean-square (RMS) surface roughness of $S_q \approx 0.93$ nm. (b) Cross-sectional HAADF-STEM image of the FeMn film. (c–f) Corresponding EDS elemental maps of Fe, Mn, Mg, and O, respectively.

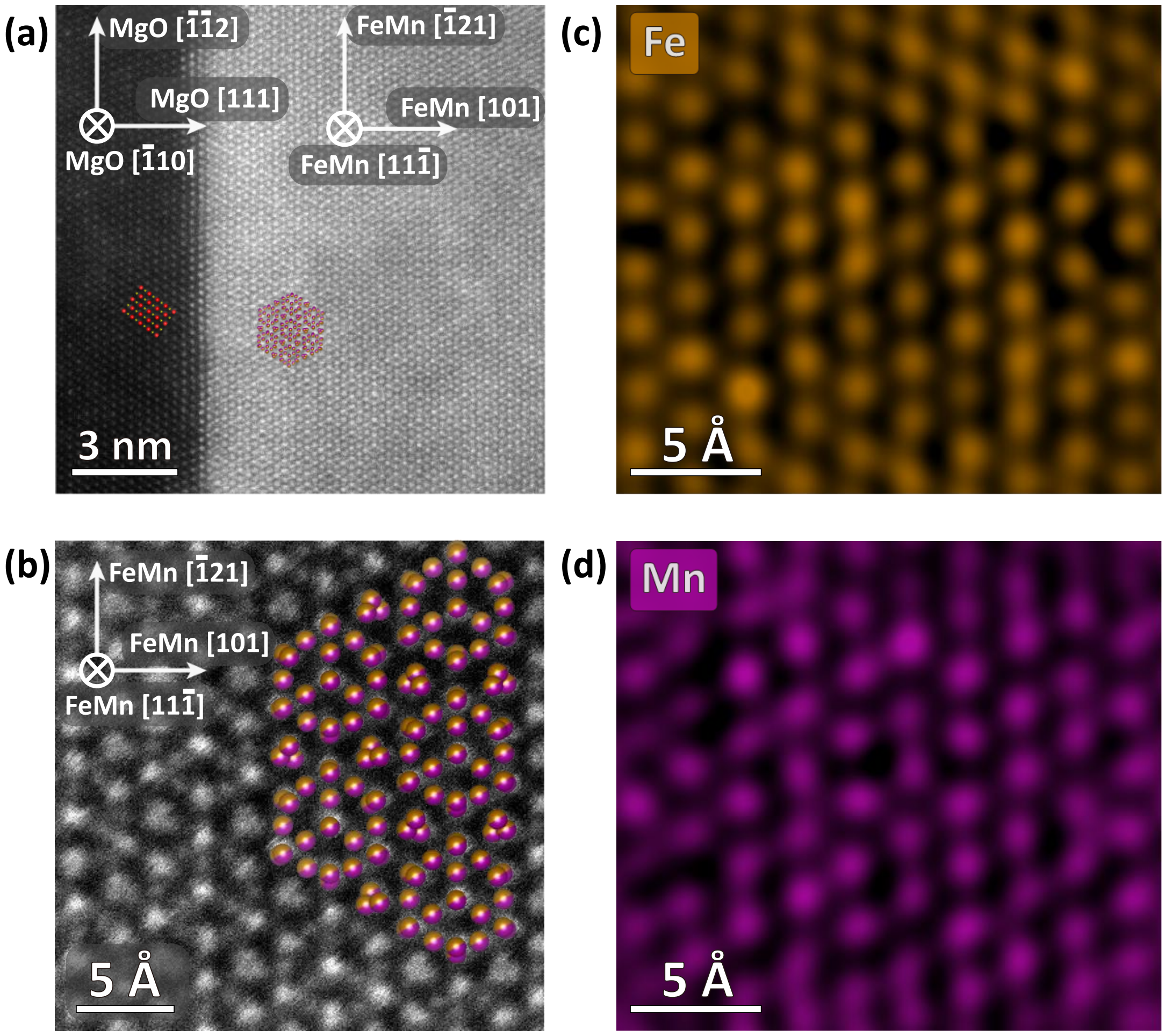

**Fig. 3.** Atomic-resolution structural characterization and elemental mapping of the FeMn film grown on MgO(111). (a) Cross-sectional HAADF-STEM image of the FeMn/MgO interface, overlaid with the projected cI58 structural model and labeled crystallographic directions. The epitaxial orientation relationship is FeMn (101) ∥ MgO (111), with the corresponding in-plane alignment FeMn $[\bar{1}\ 2\ 1]$ ∥ MgO $[\bar{1}\ \bar{1}\ 2]$. (b) Atomic-resolution HAADF-STEM image of the FeMn film, overlaid with the cI58 structural model projected along $[11\bar{1}]$. (c, d) Atomic-resolution EDS net-intensity maps of Fe and Mn, respectively, processed using a radial Wiener filter.

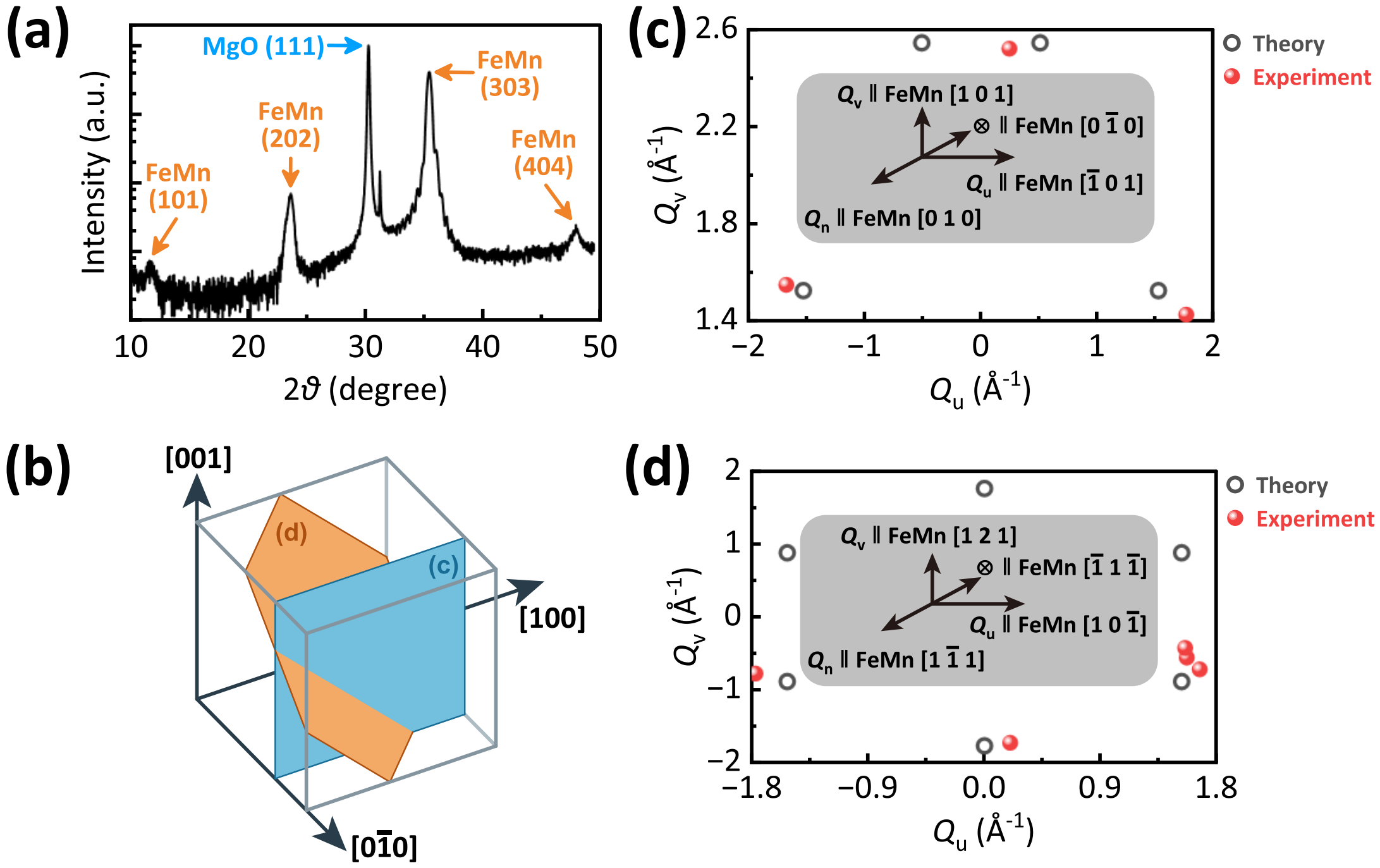

**Fig. 4.** Synchrotron X-ray diffraction characterization of FeMn films grown on MgO(111). (a) Out-of-plane XRD pattern with the FeMn reflections and the MgO(111) substrate peak labeled. (b) Geometry of the two GIWAXS slices in FeMn reciprocal space. Blue and orange indicate the central planes of the slices in (c) and (d), respectively. (c, d) Centroid positions of the experimentally observed GIWAXS scattering features (solid red circles) compared with the Bragg reflection positions calculated from the cI58 structural model (open circles) within selected reciprocal-space slices, using a lattice parameter of $a = 8.73$ Å. The slices are centered at $Q_n \approx -2.06$ $Å^{-1}$ and $Q_n \approx +2.40$ $Å^{-1}$, respectively, each with a half-width of 0.10 $Å^{-1}$. In the FeMn crystal coordinate system, the $Q_u$, $Q_v$, and $Q_n$ axes are oriented along $[\bar{1}\ 0\ 1]$, [101], and [010], respectively, in (c), and along $[1\ 0\ \bar{1}]$, [121], and $[1\ \bar{1}\ 1]$, respectively, in (d), where $Q_n$ denotes the reciprocal-space coordinate normal to each slice. Some calculated reflections are absent from the experimental patterns because the limited angular scanning range restricts the accessible reciprocal-space coverage.

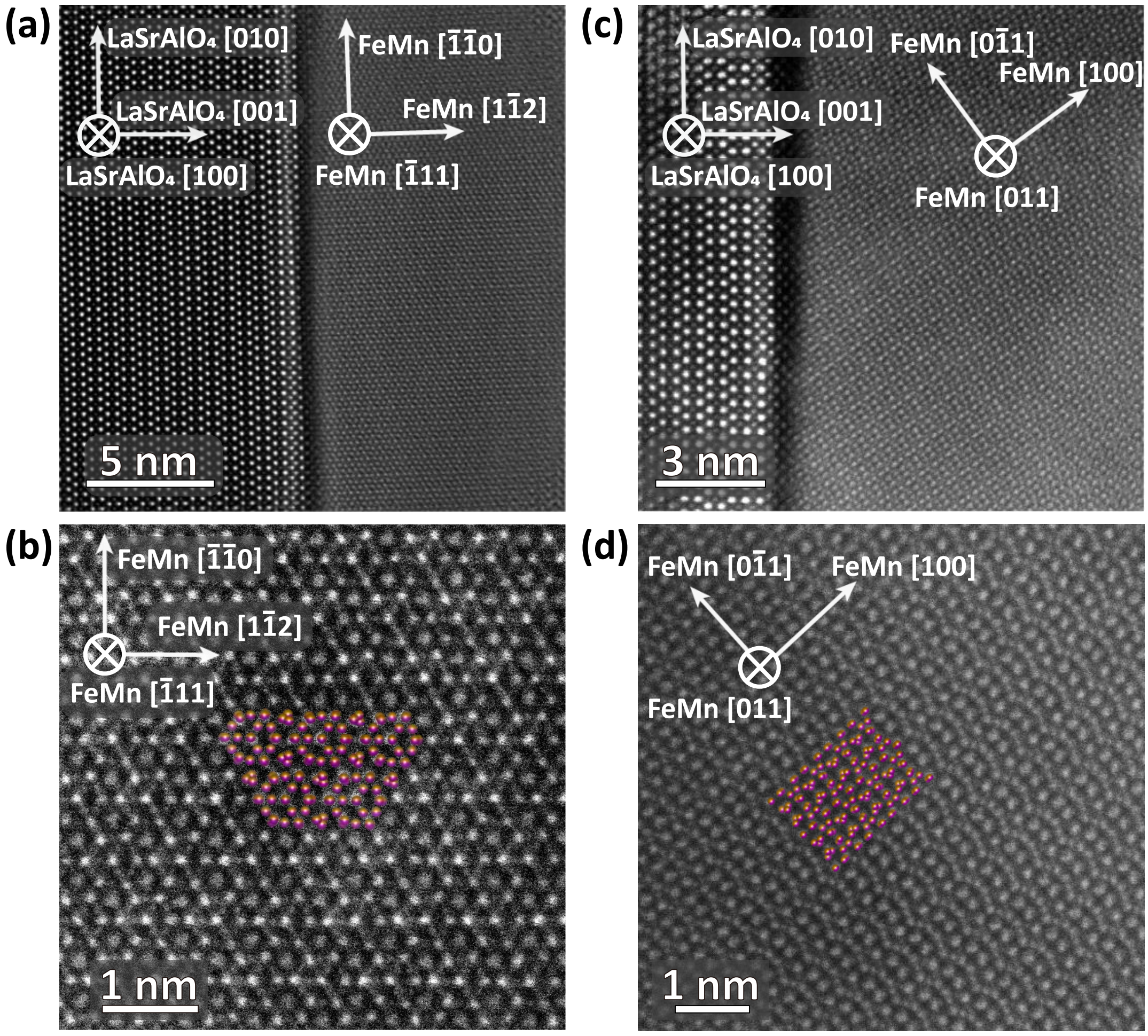

**Fig. 5.** Atomic-resolution HAADF-STEM characterization of two distinct crystallographic orientation domains in FeMn films grown on $LaSrAlO_4(001)$. (a, b) HAADF-STEM images acquired from the first orientation domain, showing atomic arrangements consistent with the cI58 structural model projected along the $[\bar{1}\ 1\ 1]$, as illustrated by the overlaid atomic model. (c, d) HAADF-STEM images acquired from the second orientation domain, exhibiting atomic arrangements consistent with the cI58 structural model projected along the [011] direction.